\documentclass[11pt,letterpaper]{article}
\usepackage[margin=1in]{geometry}
\usepackage{amsmath,amssymb,amsthm}
\usepackage{booktabs}
\usepackage{tikz}
\usepackage{biblatex}
\usepackage{xurl}
\usepackage[hidelinks,pdfusetitle]{hyperref}
\usepackage{cleveref}

\newtheorem{theorem}{Theorem}
\newtheorem{lemma}{Lemma}[section]
\newtheorem{corollary}[lemma]{Corollary}
\newtheorem{proposition}[lemma]{Proposition}
\theoremstyle{definition}
\newtheorem{definition}{Definition}[section]

\newcommand{\PPA}{\ensuremath{\mathsf{PPA}}}
\newcommand{\PPAD}{\ensuremath{\mathsf{PPAD}}}
\newcommand{\TFNP}{\ensuremath{\mathsf{TFNP}}}
\newcommand{\CH}{\mathsf{CH}}
\newcommand{\ST}{\textsc{ND-StrongTucker}}
\newcommand{\eps}{\varepsilon}
\newcommand{\R}{\mathbb R}
\newcommand{\Z}{\mathbb Z}
\newcommand{\one}{\mathbf 1}
\newcommand{\imn}[1]{\lVert #1\rVert_\infty}
\newcommand{\pos}[1]{[#1]_+}
\newcommand{\val}{\operatorname{val}}
\newcommand{\Imp}{\operatorname{Imp}}
\newcommand{\AND}{\operatorname{AND}}
\newcommand{\NAND}{\operatorname{NAND}}
\newcommand{\den}{\operatorname{den}}

\title{The \PPA-Hardness Threshold for Consensus Halving}
\author{Zhengyang Liu\thanks{Beijing Institute of Technology. Email: \texttt{zhengyang@bit.edu.cn}}
  \and Jiayang Xing\thanks{Beijing Institute of Technology. Email: \texttt{cs2024xjy@bit.edu.cn}}
  \and Yonglei Yan\thanks{Beijing Institute of Technology. Email: \texttt{yanyonglei@bit.edu.cn}}
}
\date{}

\begin{document}
\maketitle

\begin{abstract}
  In consensus halving, $n$ agents with explicit rational piecewise-constant probability densities divide an interval into two shares using at most $n$ cuts. The discrepancy is the largest absolute difference between the values any agent assigns to the shares. We prove that finding a division of discrepancy strictly below $1/3$ is \PPA-complete, raising the previous hardness bound from $1/5$. By contrast, allowing equality places the problem in \PPAD. Thus, $1/3$ is the exact threshold for \PPA-hardness unless $\PPAD=\PPA$.
\end{abstract}

\section{Introduction}\label{sec:intro}

We have $n$ cuts to divide a cake into two shares for $n$ people.
How hard is it to make both shares worth \emph{at least a third} to everyone?
Does the answer change if we ask for \emph{strictly more}?
For nonatomic valuations the Hobby--Rice theorem~\cite{HR,Pinkus} guarantees a simultaneous exact bisection with $n$ cuts.
If the agents value disjoint intervals, we can simply bisect each interval in turn.
When valuations overlap, moving one cut can upset all $n$ bisections.

In \emph{consensus halving}~\cite{SS}, each agent $i$ has a probability measure $v_i$ on $[0,1]$ given by an explicit rational piecewise-constant density.
We group the pieces into two shares $R^+,R^-$ and measure the \emph{discrepancy} by
\[
     \max_{1\le i\le n}\bigl|v_i(R^+)-v_i(R^-)\bigr|.
\]
A discrepancy of at most $\eps$ means that each share is worth at least $(1-\eps)/2$ to everyone.
Write $\CH_{\le\eps}$ and $\CH_{<\eps}$ for finding a division of discrepancy at most $\eps$ and strictly below $\eps$, respectively.
At $\eps=1/3$, the two problems differ only in whether a two-to-one split is acceptable.

Filos-Ratsikas and Goldberg proved \PPA-completeness first for inverse-exponential $\eps$~\cite{FG18} and then for inverse-polynomial $\eps$~\cite{FG22}.
Could a constant tolerance make the problem easier?
Deligkas, Fearnley, Hollender, and Melissourgos~\cite{DFHM} proved \PPA-hardness for every fixed $\eps<1/5$ by encoding a Boolean circuit in the division.
They used one agent per $\NAND$ gate and conjectured that even a constant number of agents per gate could do no better.
With ten agents we can implement $\NAND$ as long as a two-to-one split is forbidden.
Understanding why the gate fails at equality leads to a \PPAD\ upper bound for the full problem.

\begin{theorem}\label{thm:main}
For $n$ agents with explicit rational piecewise-constant densities and at most $n$ cuts,
$\CH_{<1/3}$ is \PPA-complete and $\CH_{\le 1/3}$ is in \PPAD.
\end{theorem}

Any solution at a fixed rational tolerance $0\le\eps<1/3$ solves the strict problem, and a solution at $1/3$ meets every looser tolerance.
Thus the threshold for \PPA-hardness is sharp unless $\PPAD=\PPA$.
The directed subclass \PPAD~\cite{Pap} is separated from \PPA\ relative to an oracle~\cite{BCEIP}.

\subsection{Technical Overview}\label{sec:overview}

\paragraph{Below one third.}
Suppose an agent values three blocks equally and nothing else.
If all three are uncut, two must lie in the same share, giving it at least two thirds of the agent's value.
Beating a two-to-one split therefore forces a cut inside a block.
We use this to build Boolean gates. As in~\cite{DFHM}, the sign of an uncut interval, or \emph{wire}, encodes a bit.
We run many circuit copies so that some survive cuts to the inputs.
Since each agent adds a cut to the budget, each gate must force as many cuts as it has agents even on damaged inputs.
Otherwise one spoiled copy could free a cut to spoil another.

A single agent must both read two inputs and force a private cut, limiting $\NAND$ to tolerance $1/5$ (\Cref{sec:fifth}).
We give each input a separate reader with three equal blocks, one on the input and two inside the gate.
If the input is entirely positive, both private blocks must contain some negative sign. They cannot both be entirely negative, so one must be cut.
If both inputs are bisected, however, a single cut halfway through four interleaved blocks balances both readers.

To prevent this saving we add three agents (\Cref{fig:gate}).
Two force cuts in disjoint intervals. Deleting these intervals and flipping the signs between them removes at least two cuts.
Each reader's two blocks now contain a common sign.
If the readers' signs differ, interleaving forces three more cuts. If they agree, the fifth agent forces just as many.
With exactly five cuts and intact inputs, the block order forces the output to carry an implication (\Cref{lem:and}).
Place two such gates facing each other. By parity their entrances have the same sign (true) and the middle wire the opposite sign (false).
The first gate uses this false bit to negate one input. The second tests whether the other input implies this negation, giving $\NAND$ (\Cref{prop:nand}).

Strong Tucker~\cite{DFHM} asks for neighboring grid points whose labels show both signs in each of $N$ coordinates.
We run $6N$ copies of the labeling circuit. In each copy the five-agent implication gates share a single false wire.
After accounting for the gates and output collectors, only $N$ cuts remain, so at least $5N$ copies are intact.
We encode each coordinate by counting positive bits in a row. Placing copies of each bit side by side limits disagreements between intact copies to $N$ bits, one per cut.
Rounding in steps larger than $N$ keeps the points within one grid step.

A cut between circuit copies can reverse the sign convention to its left but leaves a row uncut.
This puts every point on the boundary, where reversing the inputs reverses the label. The reversals cancel (\Cref{lem:reliable}).
A collector divides its value equally among the output wire and two end blocks, each spanning $1/6$ of its interval.
In an intact copy the sole cut splits one end block, leaving at least $5/6$ of the interval with the sign opposite the output.
For each coordinate a feedback agent gives equal weight to all $6N$ collector intervals.
Agreement among intact copies would give one sign at least $(5/6)^2=25/36>2/3$ of the agent's value (\Cref{lem:feedback}).

\paragraph{At equality.}
Below $1/3$ each pair of a reader's three blocks must meet both shares, yet the pairs have no common block.
At equality only sets worth \emph{more} than two thirds must meet both shares.
For any one agent, three such sets intersect since their complements together are worth less than one.

Place a marker for each of $n+1$ pieces on a circle. A diameter missing the markers assigns signs by side.
If this fails, some agent has more than two thirds of its value on an arc shorter than a semicircle.
All such arcs for that agent share a point. On any one arc the others cut out intervals that overlap pairwise by the three-set observation.
To point continuously toward this concentration, we give each arc a score that vanishes as its mass falls to two thirds or its length approaches a semicircle.
When all scores are low, a diameter farthest from the markers leaves a gap at each end of either semicircle.
Thus a share can exceed two thirds only slightly (\Cref{lem:response}).

How can we make all scores low at once?
Each agent controls a piece and, at high scores, requests more length and turns its marker toward the concentration.
We process requests in a fixed order, capping each at the remaining length.
A reference piece with a fixed marker gets the rest.
If it survives at a fixed point, no score can be high since a request for more would change the allocation.
Finding a fixed point of this continuous piecewise-linear map belongs to \PPAD~\cite{EY}.

If the reference piece vanished, the remaining markers and responses could rotate together.
We could fix one angle and eliminate one length by the unit sum, losing two variables.
Each surviving piece still gives an angle equation, and only the last can exhaust the cake and lose its length equation.
We rule out this excess of equations by perturbing them with distinct powers of the circumference $t$.
Any dependence would force a nonzero polynomial with bounded integer coefficients to vanish at $t$.
For sufficiently small $t$ its lowest nonzero term dominates (\Cref{lem:upper-rank}).

This gives discrepancy at most $1/3+2t$.
Even one agent may value a piece just above two thirds, defeating every signing (\Cref{sec:map}).
We therefore keep the signs and move the cuts.
On the affine branch at the fixed point, the perturbed equations determine the lengths as polynomials in $t$.
We take their constant terms. By the same coefficient bound, a share now worth more than two thirds would have been worth more than $2/3+t$ at the fixed point.

\subsection{Related Work}

With $4n$ cuts, Alon and Graur~\cite{AG} achieve discrepancy at most $1/4$ in polynomial time.
With $n$ cuts, the same task is \PPA-complete even for densities uniform on a few intervals.
Two intervals per agent suffice for inverse-polynomial tolerance~\cite{FHSZ} and three for any fixed tolerance below $1/5$~\cite{DFHM}.
We use four for every fixed rational $0\le\eps<1/3$ and five for $\CH_{<1/3}$ (\Cref{sec:blocks}).
Our \PPAD\ upper bound at equality relies on additivity.
For monotone Lipschitz valuations that need not be additive, achieving discrepancy at most $1/3$ is \PPA-complete even for three agents~\cite{DFH}.

The $n$-cut guarantee has a discrete analogue in necklace splitting.
A necklace with $n$ colors, each of even multiplicity, can be bisected with at most $n$ cuts~\cite{AW,GW}.
Reductions from consensus halving established \PPA-hardness for finding such a bisection and for discrete ham sandwich~\cite{FG22}, pizza sharing~\cite{DFM}, and fair independent sets in cycles~\cite{Haviv}.

None of these problems takes an explicit circuit as input.
Consensus halving was the first such problem shown to be \PPA-complete~\cite{FG18}.
More recently, Aisenberg~\cite{AisenbergSmith} and Liu~\cite{LiuSmith} independently proved \PPA-completeness for \textsc{Smith}~\cite{Pap}.
Given a Hamiltonian cycle in an undirected graph whose vertices all have odd degree, the task is to find another.

Sperner's problem illustrates how geometry can affect the distinction between \PPAD\ and \PPA.
Finding a tricolored triangle in a succinct planar coloring satisfying Sperner's boundary conditions is \PPAD-complete~\cite{CD}.
Grigni~\cite{Grigni} proved \PPA-completeness for a variant on nonorientable three-manifolds, and Deng et al.~\cite{DEFLQX} for a M\"obius band with suitable boundary conditions.
In \Cref{thm:main} the geometry stays fixed. The only change is whether a two-to-one split is allowed.

\section{Preliminaries}\label{sec:model}

Write $[k]=\{1,\ldots,k\}$.
Each agent $i\in[n]$ has a probability measure $v_i$ on $[0,1]$ with piecewise-constant density $\rho_i$ and cumulative value $F_i(x)=\int_0^x\rho_i(s)\,ds$.
Breakpoints and heights are rational and given in binary.
We use exact rational arithmetic and rescale intervals affinely to $[0,1]$.

\begin{definition}[Divisions]
A \emph{division} is a step function $f:[0,1]\to\{-1,+1\}$ specified by an initial sign and rational cuts in binary.
We ignore endpoints and count only sign changes as cuts.
Agent $i$'s \emph{signed discrepancy} is $D_i(f)=\int f\,dv_i$, so $v_i(R^\pm)=(1\pm D_i(f))/2$.
The \emph{discrepancy} is $E(f)=\max_i|D_i(f)|$.
We call $f$ \emph{strictly feasible} if $E(f)<1/3$.
\end{definition}

We allow at most $n$ cuts, each of polynomial bit length.
We use polynomial-time many-one reductions in $\TFNP$~\cite{MP,Pap}, allowing a fixed dummy output for violations of polynomial-time checkable input restrictions.
The defining problem of \PPA\ asks for another leaf given one in an implicit undirected graph of maximum degree two.
For \PPAD\ the graph is directed with in-degree and out-degree at most one, and we seek another endpoint given a source.

Exact consensus halving belongs to \PPA\ for cumulative values given by piecewise-linear circuits~\cite{DFMS}.
Here each $F_i$ is a rational linear combination of $1$, $x$ and $\max\{0,x-b\}$ over breakpoints $b$.
Exact division therefore gives all our \PPA\ upper bounds for consensus halving.

For the sharper upper bound at equality we use the piecewise-linear fixed-point theorem of Etessami and Yannakakis~\cite{EY}.
Consider a continuous self-map of a nonempty bounded polytope given by polynomially many rational inequalities.
Suppose a polynomial-time algorithm can test membership and select an affine formula valid at the query point by adaptive rational linear comparisons.
If all descriptions have polynomial bit length, finding an exact rational fixed point of polynomial bit length belongs to \PPAD.

Tucker's lemma gives a combinatorial proof of consensus halving~\cite{SS} and supplies our source of hardness.
The two-dimensional Tucker problem is already \PPA-complete~\cite{ABB}.
We use the following \PPA-complete variant~\cite{DFHM}.

\begin{definition}[\ST\ of width eight]\label{sec:source}
The input is a Boolean circuit computing $\lambda:[8]^N\to\{-1,+1\}^N$, where $N\ge2$ is part of the input.
At every boundary point $z$ (some coordinate is $1$ or $8$), we require $\lambda(\bar z)=-\lambda(z)$ for $\bar z=9\one-z$.
Find $N$ points, allowing repetitions, at pairwise $\ell_\infty$ distance at most one that \emph{cover all labels}, meaning that both signs occur in each coordinate of their labels.
\end{definition}

We can enforce the boundary condition without changing any valid labeling.
Use the given circuit $C$ in the interior and assign $(C(z),-C(z))$ to each boundary pair $(z,\bar z)$ with $z<_{\mathrm{lex}}\bar z$.

\section{Hardness Below One Third}\label{sec:hard}

To prove the lower bound in \Cref{thm:main}, we evaluate the labeling circuit of \Cref{sec:source} on nearby inputs, as in~\cite{DFHM,FG18,FG22,FHSZ}.
To limit the cuts available to separate the inputs, each gate must use its full share even when an input is cut.

A \emph{wire} is an interval $J$ of positive length with value $\val(J)=|J|^{-1}\int_J f(x)\,dx$.
It is \emph{pure} if $|\val(J)|=1$.
Each gate occupies a private interval.
We count all cuts strictly inside it, including cuts at internal block boundaries or in gaps.
A later gate reads the output by assigning mass to an interval inside the gate.

Since the shares are interchangeable, we read signs relative to the sign $P$ just inside the gate's entrance.
For a gate on $[a,b]$, $P=f(a^+)$ in the forward orientation and $P=f(b^-)$ after reflection.
With $+$ denoting true, a gate for $g$ on pure physical inputs $x,y$ must give pure output $P\,g(Px,Py)$ in every strictly feasible placement attaining its lower bound on internal cuts.

\subsection{Single-Agent Gates}\label{sec:fifth}

Suppose a single agent reads two independent inputs of masses $a_1,a_2$ and places its remaining mass in a private interval containing an output wire of mass $w$.
For discrepancy at most $\eps$, we want to force a private cut for arbitrary input values in $[-1,1]$ and to compute $\NAND$ on pure inputs whenever there is just one private cut.
These requirements imply
\begin{equation}\label{eq:singleforce}
  1-2(a_1+a_2)>\eps
  \qquad\text{and}\qquad
  \min\{a_1,a_2\}\ge\eps+w .
\end{equation}
Indeed, the inputs can cancel up to $a_1+a_2$ of the mass of an uncut private interval, leaving minimum absolute discrepancy $\max\{0,1-2(a_1+a_2)\}$.

For the second inequality, take $P=+$ and slide a cut from left to right.
By the first inequality the signed discrepancy rises continuously from below $-\eps$ to above $\eps$.
On $(+,+)$ it must reach $\eps$ by the left end of the output wire, since a feasible cut farther right would spoil the negative output.
On $(+,-)$ it must still be at most $-\eps$ at the right end.
Subtracting the first endpoint value from the second gives $2w-2a_2\le-2\eps$, hence $a_2\ge\eps+w$ and symmetrically $a_1\ge\eps+w$.

Combining the two inequalities in \Cref{eq:singleforce} gives $5\eps<1$.
For the strict test $|D_i(f)|<\eps$ with $\eps>0$, the first inequality weakens to $1-2(a_1+a_2)\ge\eps$ and the endpoint comparisons still hold, giving $5\eps\le1$.
The gate in~\cite{DFHM} attains equality with mass $1/5$ on each input and masses $1/5,0,2/5$ before, on and after the output wire.
For $P=+$ a cut in the wire gives signed discrepancy $(x+y-1)/5$.
On pure inputs this is $1/5$ on $(+,+)$ and at most $-1/5$ otherwise, so $|D_i(f)|<1/5$ forces the correct output.

\subsection{Implication and NAND}\label{sec:layout}

Giving each input its own reader lets us compute $\Imp(x,y)=x\lor\neg y$, the implication $y\Rightarrow x$.
The gate occupies $[0,28]$ and reads length-two wires $X,Y$, which also denote their values.

\begin{figure}[htbp]
\centering
\begin{tikzpicture}[x=.445cm,font=\small]
\node at (-6.25,.33) {(a)};
\draw[fill=black!8] (-5.1,0) rectangle (-3.1,.66);
\node at (-4.1,.33) {$X$};
\draw[fill=black!8] (-2.6,0) rectangle (-0.6,.66);
\node at (-1.6,.33) {$Y$};
\draw[dashed] (0,0)--(6,-.80) (5,0)--(11,-.80) (21,0)--(15,-.80) (28,0)--(22,-.80);
\draw (11,0)--(11,-.80) (15,0)--(15,-.80);
\node[font=\scriptsize] at (13,-.40) {Flip $+\!\leftrightarrow\!-$};
\foreach \l/\r/\lab/\shade/\fnt in {
  0/1/D_L/16/\scriptsize,
  1/3/A_1/8/\small,
  3/5/D_1/16/\small,
  5/11/K/25/\small,
  11/13/B_1/8/\small,
  13/15/A_2/8/\small,
  15/21/H/25/\small,
  21/22/D_2/16/\scriptsize,
  22/24//0/\small,
  24/25/D_2/16/\scriptsize,
  25/27/B_2/8/\small,
  27/28/D_R/16/\scriptsize}{
 \draw[fill=black!\shade] (\l,0) rectangle (\r,.66);
 \node[font=\fnt] at ({(\l+\r)/2},.33) {$\lab$};}
\foreach \a in {0,1,3,5,11,13,15,21,22,24,25,27,28}{
 \draw (\a,.66)--(\a,.74);
 \node[above,font=\scriptsize,inner sep=1.1pt] at (\a,.75) {$\a$};}
\node at (4.85,-1.13) {(b)};
\foreach \l/\r/\lab/\shade/\fnt in {
  6/7/D_L/16/\scriptsize,
  7/9/A_1/8/\small,
  9/11/D_1/16/\small,
  11/13/B_1/8/\small,
  13/15/A_2/8/\small,
  15/16/D_2/16/\scriptsize,
  16/18//0/\small,
  18/19/D_2/16/\scriptsize,
  19/21/B_2/8/\small,
  21/22/D_R/16/\scriptsize}{
 \draw[fill=black!\shade] (\l,-1.46) rectangle (\r,-.80);
 \node[font=\fnt] at ({(\l+\r)/2},-1.13) {$\lab$};}
\draw[thick] (11,-.80)--(15,-.80) (11,-1.46)--(15,-1.46);
\draw[double] (11,-1.46)--(11,-.80) (15,-1.46)--(15,-.80);
\foreach \a/\s in {6/+,8/a,10/z,12/b,14/-a,17/-z,20/-b,22/-}{
 \node[anchor=base] at (\a,-1.79) {$\s$};}
\end{tikzpicture}
\caption{(a) The implication gate with its two external inputs.
The white gap in $D_2$ is the output.
(b) Delete $K,H$ and reverse the signs on $B_1,A_2$.
The signs below the blocks give the witnesses for a strictly feasible five-cut placement with pure inputs and entrance sign $+$.
Here $a=-X$, $b=Y$, and $z$ is the sign at the midpoint of $D_1$.}
\label{fig:gate}
\end{figure}
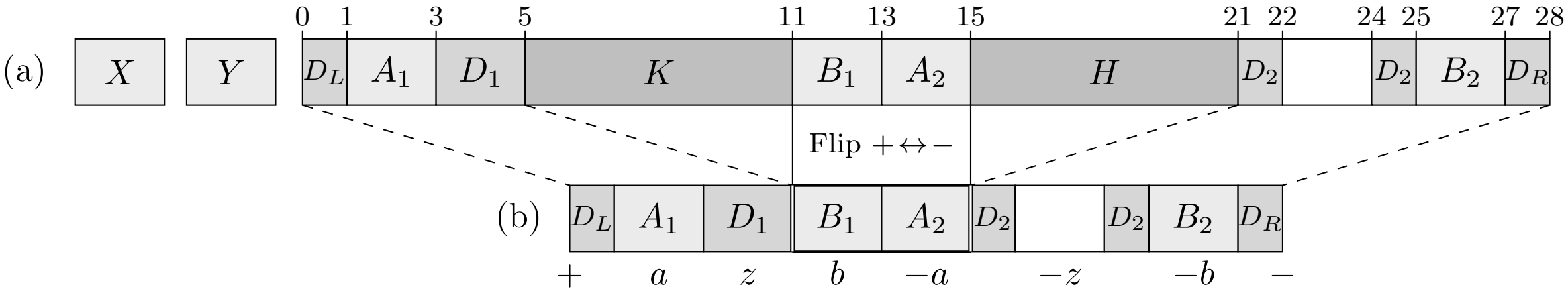

Each agent has density $1/6$ on six units of support.
In \Cref{fig:gate}(a), reader $A$ values $X,A_1,A_2$ and reader $B$ values $Y,B_1,B_2$, each block of length two.
Agent $D$ values the unit end blocks $D_L,D_R$ and two central blocks $D_1,D_2$ of length two each.
The two units of $D_2$ flank the output wire $[22,24]$, a gap of zero value to $D$.
Agents $K,H$ each value only the length-six block bearing their name.
Strict feasibility requires each sign to occupy more than two and less than four units of each support.
For a reader, this means that a pure block forces the opposite sign to occur in each of the other two.

\begin{lemma}[Five Cuts and Implication]\label{lem:and}
For arbitrary inputs, strict feasibility for the five agents requires at least five cuts in $(0,28)$.
In every strictly feasible placement with exactly five cuts and pure inputs, the output is pure with sign $P\,\Imp(PX,PY)$.
\end{lemma}
\begin{proof}
Each of $K,H$ requires an interior cut. Delete these two blocks, join the remaining intervals and reverse the signs on $B_1\cup A_2$ as in \Cref{fig:gate}(b).
If a deleted block contained $j\ge1$ cuts including its endpoints, the signs on its two sides differed exactly when $j$ was odd.
Reversal changes this parity, so the new join contributes $(j-1)\bmod 2$ cuts.
Each deletion therefore saves at least one cut.
To prove the lower bound it remains to find three alternations among signs witnessed on open subintervals of the surviving blocks.

\emph{Counting cuts.}
Before reversal the two private blocks of $A$ could not both be pure with the same sign, since that sign would occupy four units.
After reversal $A_1,A_2$ therefore share a sign $u$.
Similarly $B_1,B_2$ share a sign $v$.
If $u\ne v$, the four reader blocks in order give $u,v,u,v$, forcing three cuts.

Suppose instead that $u=v$.
At least one of $D_1,D_2$ contains $-u$, since together they carry four units of $D$'s support.
Its two neighboring reader blocks supply $u$, forcing two alternations.
An occurrence of $-u$ in either end block gives a third.
If both end blocks are purely $u$, then $D$ needs more than two units of $-u$ in $D_1\cup D_2$.
Both central blocks must contain $-u$, giving the subsequence $u,-u,u,-u,u$.
In every case at least three cuts survive, proving the five-cut bound.

\emph{Reading the output.}
Now suppose both inputs are pure and we use exactly five cuts. Precisely three cuts survive.
Normalize $P=+$ by reversing all signs if necessary.
The exit sign is $-$.
Before reversal of the middle blocks, each of $A_1,A_2$ had to contain $-X$, and together they could not be purely $-X$.
One of them therefore has an interior cut.
The same argument applies to $B_1,B_2$ with $-Y$.
These cuts survive the contraction.

The two reader cuts leave at most one cut for the spans of $D_1,D_2$, including the output gap.
If both spans are uncut, their signs must differ, since otherwise four units of $D$ would have the same sign.
If one span contains an interior cut, the two end blocks are uncut and contribute one unit of each sign.
The cut block must then give more than one unit to the sign opposite the uncut block.
This excludes a cut at the midpoint of $D_1$ or anywhere in the closed output gap of $D_2$.
In either case the midpoint and the gap have opposite signs $z,-z$.

We can now read the truth table from the order of the witnesses.
Choose occurrences of the physical signs $-X,-Y$ in the respective reader blocks.
After reversal the witnesses, including the two ends, read \[ +,\ a,\ z,\ b,\ -a,\ -z,\ -b,\ -, \qquad a=-X,\quad b=Y. \]
We claim $z=\AND(a,b)$.
\begin{itemize}
\item If $a=b=+$ and $z=-$, the subsequence $+,-,+,-,+,-$ forces five cuts.
\item If $a=-$ and $z=+$, omitting the two $B$ witnesses gives $+,-,+,+,-,-$.
All three cuts are spent, so there is no cut between the two consecutive $+$ witnesses or between the last two $-$ witnesses.
These spans contain $B_1,B_2$, contradicting the required cut in a $B$ block.
\item If $b=-$ and $z=+$, omitting the two $A$ witnesses gives $+,+,-,-,+,-$.
The same count leaves no cut inside either $A$ block.
\end{itemize}
The gap lies outside the reversed region, so its physical sign is $-z=X\lor\neg Y$.
Restoring the entrance sign gives the claim.
\end{proof}

Five cuts suffice even for exact balance.
For pure inputs, normalize the entrance sign to $+$ and use \Cref{tab:templates}.

\begin{table}
\centering
\caption{Exact five-cut placements for the implication gate.}
\label{tab:templates}
\begin{tabular}{@{}ccc@{}}
\toprule
Relative Inputs $(PX,PY)$ & Cut Positions & Relative Output \\
\midrule
$(+,+)$ & $2,8,12,18,25$ & $+$\\
$(+,-)$ & $2,8,12,18,27$ & $+$\\
$(-,+)$ & $8,12,14,18,21$ & $-$\\
$(-,-)$ & $2,8,15,18,26$ & $+$\\
\bottomrule
\end{tabular}
\end{table}

For fractional inputs, round each $u$ to its sign $s$, taking $s=+$ at zero, and start with the corresponding row.
The corresponding reader has one intact private block of sign $-s$ and one bisected block.
If the bisected block starts with sign $\eta$, move its cut from $c$ to $c+\eta(s-u)$.
The reader's signed length becomes $2u-2s+2(s-u)=0$.
The shift has magnitude at most one and stays within the closed block.
In each row the two shifts keep all cuts distinct and leave the auxiliary agents and the output unchanged.

Implication alone cannot produce a false bit from all-true inputs.
The odd cut count in \Cref{lem:and} supplies the missing constant.

\begin{proposition}[A Ten-Agent $\NAND$ Gate]\label[proposition]{prop:nand}
For any external inputs, ten agents force at least ten internal cuts under the strict bound and admit exact balance with ten cuts.
For pure inputs $x,y$, every strictly feasible ten-cut placement with entrance sign $P$ has pure output $P\,\NAND(Px,Py)$ and exit sign $P$.
\end{proposition}
\begin{proof}
Place an implication gate on $[0,28]$ and its reflection on $[30,58]$.
The first reads $(W_\bot,x)$, where $W_\bot=[28,30]$.
The second reads $(U,y)$, where $U$ is the first output.
By \Cref{lem:and} each gate requires five interior cuts whatever the values of $W_\bot,U$.
With ten cuts in $(0,58)$ none can lie in $[28,30]$.
By parity $W_\bot$ has sign $-P$ and the pair exits with sign $P$, which is also the reflected gate's reference sign.

For pure inputs the two outputs are \[ U=P\,\Imp(-1,Px)=-x, \qquad V=P\,\Imp(PU,Py)=P\,\NAND(Px,Py). \]
For arbitrary inputs use the exact placements above, first with $W_\bot=-P$ and then with the resulting $U$.
The two placements agree on the intervening wire.
\end{proof}

\subsection{Input Encoding}\label{sec:encode}

To evaluate the labeling on neighboring points, we arrange $T=6N$ copies with at most $N$ cuts left for their inputs.
We absorb the resulting disagreements by encoding each coordinate in unary as in~\cite{DFHM}, with stride $r=2N+1$ and row length $L=7r$.

For $x\in\{-1,+1\}^{N\times L}$, let $a_i$ count the positive entries in row $i$ and put \[ \Phi_i(x)=\left\lceil \frac12+\frac{a_i}{r}\right\rceil, \qquad \widehat\lambda(x)=\lambda(\Phi(x)). \]
The odd stride $r$ keeps the argument of the ceiling away from integers.
The two arguments for $x$ and $-x$ sum to eight, so $\Phi(-x)=9\one-\Phi(x)$.
Each coordinate lies in $[8]$, with a constant row giving a boundary coordinate.
Changing at most $N$ bits in a row changes its decoded coordinate by at most one.

The input region $I$ consists of $N$ consecutive row intervals $I_i$, each divided into $L$ bit intervals $I_{i,j}$.
Each bit interval consists of $T$ consecutive cells $I_{i,j}^k$ of length two.
Copy $k$ reads $x^k_{i,j}=\val(I_{i,j}^k)$.
For any two copies with pure input cells, each bit $(i,j)$ on which they disagree requires a distinct cut inside $I_{i,j}$.

\subsection{Circuits and Feedback}\label{sec:collect}

We use the same false wire for all gates of a copy.
Implement $\widehat\lambda$, including the row counts and comparisons, by a polynomial-size circuit of implications and this constant.
Give each output coordinate its own final gate by inserting double negations as needed, then pad to an even number $G\ge N$ of gates.

At the right end of the cake, the circuit region $C$ consists of $T$ consecutive copies $C^1,\ldots,C^T$.
In each copy, place the $G$ gates in topological order, reflect every second gate, and put the shared false wire between the first two.
Let $P_k$ be the sign just inside the left end of $C^k$.
If a strictly feasible division uses $5G$ cuts inside $C^k$, each gate uses five and no cut lies at a join or on the false wire.
By parity every gate has reference sign $P_k$, and the copy exits with sign $P_k$.
On a pure input $x^k$, induction in circuit order gives the physical output \begin{equation}\label{eq:physical} P_k\,\widehat\lambda(P_k x^k)=P_k\,\lambda\bigl(\Phi(P_k x^k)\bigr). \end{equation}

To detect agreement in a coordinate, we want one agent to see the average of the corresponding outputs.
A \emph{collector} copies each pure output, with reversed sign, onto at least five sixths of a private interval when given just one cut.

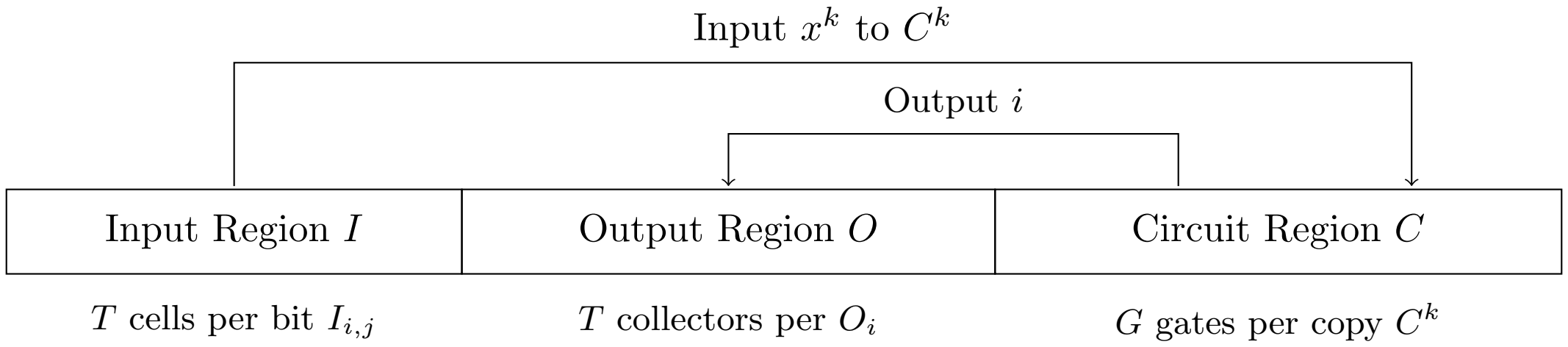
\begin{figure}
\centering
\begin{tikzpicture}[font=\small]
\foreach \a/\b/\name in {0/4.1/{Input Region $I$},4.1/8.9/{Output Region $O$},8.9/14/{Circuit Region $C$}}{
 \draw (\a,0) rectangle (\b,.76);
 \node at ({(\a+\b)/2},.38){\name};}
\node[font=\footnotesize] at (2.05,-.43){$T$ cells per bit $I_{i,j}$};
\node[font=\footnotesize] at (6.5,-.43){$T$ collectors per $O_i$};
\node[font=\footnotesize] at (11.45,-.43){$G$ gates per copy $C^k$};
\draw[->] (2.05,.79) --(2.05,1.9)--node[above]{Input $x^k$ to $C^k$}(12.65,1.9)--(12.65,.79);
\draw[->] (10.55,.79)--(10.55,1.26)--node[above,font=\footnotesize]{Output $i$}(6.5,1.26)--(6.5,.79);
\end{tikzpicture}
\caption{The order of the intervals and the direction in which values are read.
Feedback agent $\gamma_i$ averages the signs over the $T$ collectors in $O_i$.}
\label{fig:global}
\end{figure}

Between $I$ and $C$ place the output region $O=O_1\cup\cdots\cup O_N$ as in \Cref{fig:global}, with the $O_i$ consecutive.
For coordinate $i$, the interval $O_i$ contains $T$ consecutive collector intervals $O_i^k$ of length twelve.
Collector $(i,k)$ assigns mass $1/3$ uniformly to the output wire for coordinate $i$ of copy $k$ and to each of two private wings of length two at the ends of $O_i^k$.
The wings are separated by a gap of length eight.
Feedback agent $\gamma_i$ has constant density on all of $O_i$ and zero density elsewhere.

An uncut collector interval gives four units to one sign, violating strict feasibility.
If the output is pure with sign $y$, a single cut in $O_i^k$ must split a wing, since opposite pure wings would leave discrepancy $1/3$.
The intact wing and the gap therefore have sign $-y$.
Even assigning the entire cut wing to $y$ gives $-y\,\val(O_i^k)\ge8/12=2/3$.

The instance has $q=(5G+N)T+N$ agents and a budget of $q$ cuts.
The gates and collectors require $(5G+N)T$ cuts in disjoint open intervals.
Only $N$ cuts remain for the inputs and any excess cuts elsewhere.

\subsection{Decoding}\label{sec:decode}

Fix a strictly feasible division using at most $q$ cuts.
Reverse all signs if necessary so that the rightmost piece has sign $+$.
Call copy $k$ \emph{good} if all its input cells are pure, its circuit interval contains exactly $5G$ interior cuts, and each of its collector intervals contains one interior cut.
Write $\mathcal G$ for the set of good copies.

One cut between copies can reverse all reference signs to its left.
Antipodality lets us remove $P_k$ from \Cref{eq:physical} even then.

\begin{lemma}[Reliable Copies]\label{lem:reliable}
Every strictly feasible division using at most $q$ cuts has at least $5N$ good copies.
After normalization, each good copy $k$ outputs $\lambda(\Phi(x^k))$, and the points $\Phi(x^k)$ for $k\in\mathcal G$ are pairwise within $\ell_\infty$ distance one.
\end{lemma}
\begin{proof}
Write $\nu(J)$ for the number of cuts strictly inside $J$.
Charge copy $k$ the excess \[ d_k=\sum_{i,j}\nu(I_{i,j}^k)+\bigl(\nu(C^k)-5G\bigr)+\sum_i\bigl(\nu(O_i^k)-1\bigr). \]
All terms are nonnegative integers and $d_k=0$ exactly for good copies.
The intervals have disjoint interiors, so $\sum_k d_k\le q-(5G+N)T=N$.
Hence $|\mathcal G|\ge T-N=5N$.
A cut at a gate join counts against the copy, while a cut between two input cells leaves both cells pure.

If $\nu(I)=N$, every circuit copy uses the even minimum $5G$ and there are no cuts between copies.
Normalization at the right end gives $P_k=+$ throughout $C$.
Otherwise at least one row interval $I_s$ is uncut.
For every good copy, $\Phi(x^k)$ is then on the boundary.
Antipodality gives $\widehat\lambda(-x^k)=-\widehat\lambda(x^k)$, so \Cref{eq:physical} gives $\lambda(\Phi(x^k))$ for either reference sign.

Finally, two good copies differ on at most $N$ bits since each difference costs a cut inside its bit interval.
The stride in \Cref{sec:encode} gives the distance bound.
\end{proof}

Since at least five sixths of the copies are good, they dominate the feedback in every coordinate.

\begin{lemma}[Label Coverage]\label{lem:feedback}
The points $\{\Phi(x^k):k\in\mathcal G\}$ cover all labels.
\end{lemma}
\begin{proof}
If all good outputs have sign $y$ in coordinate $i$, each good collector satisfies $-y\,\val(O_i^k)\ge2/3$.
The other collectors contribute at worst $-1$ each.
Thus agent $\gamma_i$ has discrepancy at least \[ -y\,\val(O_i)\ \ge\ \frac{(T-N)(2/3)-N}{T}=\frac7{18}>\frac13. \]
This contradicts strict feasibility.
\end{proof}

\begin{proof}[Proof of the Lower Bound in \Cref{thm:main}]
By \Cref{lem:reliable,lem:feedback}, the good copies give pairwise neighboring points covering all labels.
Apply the polynomial-time pruning lemma of~\cite{DFHM} to obtain at most $N$ such points and pad by repetition.
The construction uses $NLT$ input cells and $(G+N)T$ constant-size gadgets.
All lengths, densities and rescaled endpoints have polynomial descriptions, and we identify good copies by rational comparisons.
This proves \PPA-hardness of $\CH_{<1/3}$ with at most five blocks per agent.
Membership follows from \Cref{sec:model}.
\end{proof}

\subsection{Value Blocks}\label{sec:blocks}

A $k$-block uniform density is constant and positive on a union of at most $k$ intervals and vanishes elsewhere.
Only $D$ needs five blocks in our reduction, because the output wire splits $D_2$.
Six blocks suffice if each agent's blocks must be equally long.
For a fixed tolerance below $1/3$, we can instead fit the wire inside $D_2$ and use just four blocks.

\begin{corollary}[Restricted Valuations]\label[corollary]{cor:blocks}
Both $\CH_{<1/3}$ and $\CH_{\le\eps}$ for every fixed rational $0\le\eps<1/3$ remain \PPA-complete when each density is uniform on six separated blocks of equal length.
For $\CH_{\le\eps}$, four-block uniform densities also suffice.
\end{corollary}
\begin{proof}
\emph{Six blocks.}
Insert a blank unit between consecutive unit intervals within $I$ and within each circuit copy.
Each gate agent now values six separated units, and each wire consists of two separated units.
A collector values its two input units and two wings of length three, each with value only on the first and third units.
Separate the wings by a gap of length twelve.
Group the $T=6N$ collectors of a coordinate into six runs of $N$ consecutive collectors with blanks between runs.
The feedback agent values the six runs equally, each on its entire length $18N$.

An uncut collector interval gives one sign four valued units.
With pure input $y$ and one internal cut, opposite pure wings would give discrepancy $1/3$.
Thus the cut splits the support of one wing, possibly in its middle blank.
The other wing and the central gap have sign $-y$, giving $-y\,\val(O_i^k)\ge(12+3-3)/18=2/3$.
The feedback value is still the average of the collector values.

Contract the blanks in $I$ and the circuit copies, leaving the collector intervals intact because feedback agents value their full lengths.
The removed blanks have zero value for everyone, so contraction preserves all values and cannot add cuts.
Defining good copies after contraction, we recover the five-cut gates and the bounds in \Cref{lem:reliable,lem:feedback}.

\emph{Four blocks.}
Close the output gap in $D_2$ and set $w=1-3\eps>0$.
Each input cell and the false wire now have length $w$.
Give each reader three blocks of length $w$, including its input.
Leave the lengths valued by $D,K,H$ unchanged.
Give each collector two wings of length $w$ separated by a gap of length $4w$.
Use the interval of length $w$ centered at the midpoint of $D_2$ as the output.

The reader blocks retain their order and equal masses, so the counting argument of \Cref{lem:and} still forces five cuts.
With pure inputs and exactly five cuts, the same witness argument gives the correct sign at the midpoint of $D_2$.
We need this sign on the whole output wire.

The readers use at least two of the three cuts left after contraction.
If $D_2$ contains a cut, $D_L,D_R$ cancel and $D_1$ is pure with some sign $s$.
Writing $v=\val(D_2)$ gives $|s+v|\le3\eps$, whence $|v|\ge w$.
On a length-two block with one cut, $|v|$ is the distance of that cut from the midpoint.
The output wire has half-length $w/2$ and is therefore pure.
The scaled collectors give the same $2/3$ bound, completing the reduction.
\end{proof}

\subsection{The Gate at Equality}\label{sec:equality}

At equality, two uncut private blocks of opposite signs satisfy a reader regardless of its input.
We can therefore satisfy the entire gate without reading either input.

\begin{proposition}[Four Cuts at Equality]\label[proposition]{prop:four-cuts}
At discrepancy at most $1/3$, four cuts suffice for the gate of \Cref{fig:gate} on every input and are necessary in the worst case for a fixed entrance sign.
A fixed pattern of $(4G+N)T$ cuts achieves discrepancy $1/3$ in every instance of the reduction.
\end{proposition}
\begin{proof}
Cut each gate at $3,5,8,18$ in its local coordinates.
For entrance sign $+$ the private signed lengths of $(D,K,H,A,B)$ are $(2,0,0,0,0)$.
Reversing the entrance sign negates this vector.
Each reader has only two further units of support.
Leave $I$ uncut and bisect every collector interval.
The wings cancel, and each feedback agent sees equal lengths of both signs.
Alternating signs at exactly these cuts gives discrepancy $1/3$ for every $D$ and at most $1/3$ for everyone else.

For necessity take $P=X=+$ and $Y=-$.
Mark one required interior cut in each of $K,H$.
With only these cuts, $D$ is monochromatic.
Suppose there is one more cut $c$, possibly in $K$ or $H$.
If $c\le3$ or $c\ge25$, at least five units of $D$ have the same sign.
If $3<c\le13$, then $X,A_1,A_2$ are all positive.
If $13<c<25$, then $Y,B_1,B_2$ are all negative.
Each case violates the bound.
\end{proof}

Even insisting on five cuts fails to restore the truth table.
For $P=X=Y=+$, cuts at $1,3,8,12,18$ give signed lengths $(0,0,0,2,0)$ for $(D,K,H,A,B)$ and a negative output.
Reader $A$ can now leave both private blocks intact.

\section{PPAD Membership at Equality}\label{sec:upper}

Why does the reader in \Cref{sec:equality} lose its force?
Under the strict bound each pair of its blocks must meet both shares, yet the three pairs have no common block.
At equality only sets of mass \emph{greater} than $2/3$ must meet both shares.
For any valuation, every three such sets intersect.
We use this fact to sign $n+1$ pieces by a diameter of a circle.
A fixed point gives discrepancy at most $1/3+2t$, where $t$ is the circumference. We then keep the signs and move the cuts to reach $1/3$.

\subsection{Circular Responses}\label{sec:semicircle}

Let $m=n+1$ and $0<t<1/4$.
Partition $[0,1]$ into consecutive pieces of nonnegative lengths $r_0,\ldots,r_n$ summing to one, with endpoints $x_j=\sum_{a<j}r_a$ for $0\le j\le n+1$.
Give piece $j$ an angle $\theta_j\in\R/t\Z$.
A direction $\alpha$ assigns $+$ to the pieces in the open semicircle centered at $\alpha$ and $-$ to the rest.

Fix an agent. Let $p_j$ be the mass of piece $j$ and $p(J)=\sum_{j\in J}p_j$.
For a diameter missing all markers, either sign class can violate the bound only if its mass exceeds $2/3$.
Consider every set $J$ of such mass whose angles fit in an open semicircle.
Its unique shortest closed spanning arc $I_J=[a_J,b_J]$ has length $\ell_J<t/2$ and runs counterclockwise from $a_J$ to $b_J$.
Its complement is the unique gap longer than $t/2$.

\emph{All these arcs share a point} whenever the family is nonempty.
Indeed, any three eligible sets, allowing repetitions, share a piece of positive mass since their complements have total mass less than one.
Fix one arc $I$.
Each intersection $I\cap I_J$ is an interval on $I$, as we see by cutting the circle outside $I\cup I_J$.
Triple intersection makes these intervals pairwise intersecting, so they have a common point.
Lift all arcs through the same lift of that point.
Then $\max_J a_J\le\min_J b_J$, and the left endpoints differ by less than $t/2$.
This determines the lifts up to a common multiple of $t$.

The largest left endpoint lies in every arc, but it can jump when a new set qualifies.
To make the response continuous, we give each arc a score that vanishes as its mass falls to $2/3$ or its length grows to $t/2$.
Set
\begin{equation}\label{eq:score}
  h_J=\min\bigl\{p(J)-2/3,\,2m(t/2-\ell_J)\bigr\},
  \qquad H=\max_J h_J,
\end{equation}
with $H=0$ for an empty family.
The factor $2m$ accounts for the two sign changes per marker in one turn.
For $H>t/4$, we shift each left endpoint back in proportion to its score deficit and set
\begin{equation}\label{eq:angle}
  \widetilde\phi=\max_J\{a_J-4(H-h_J)\},
  \qquad \phi=\widetilde\phi\bmod t.
\end{equation}
An arc of maximum score pays no penalty.
The response therefore lies in every such arc, since
\[
   \max_{J:h_J=H}a_J\ \le\ \widetilde\phi\ \le\ \max_J a_J\ \le\ \min_J b_J.
\]
Write $H_i,\phi_i$ for agent $i$'s score and response. Small scores give a common signing.

\begin{lemma}[Circular Responses and a Common Signing]\label{lem:response}
For each agent, $H$ is continuous and $\phi$ is continuous as a circle-valued function on $H>t/4$.
A common rotation preserves $H$ and rotates $\phi$ by the same amount.
Both quantities are independent of the angles of pieces of zero mass for this agent.
If $H_i<t$ for all agents, a single direction gives discrepancy at most $1/3+2t$.
\end{lemma}
\begin{proof}
Rotating the pieces preserves all masses and arc lengths and translates the lifted endpoints by a common amount.
This gives the rotation property directly from \Cref{eq:score,eq:angle}.

\emph{Continuity.}
Extend $h_J$ by zero to all other nonempty sets.
For fixed $J$, the shortest covering length equals $t$ minus the largest cyclic gap.
Locally we can cut the circle away from the angles and sort them.
The length is continuous even at ties, and the score vanishes as the mass decreases to $2/3$ or the length increases to $t/2$.
Thus each $h_J$ and their maximum $H$ are continuous.

At a point with $H>t/4$, choose a positive-score arc as local reference.
Each positive-score set has a unique gap longer than $t/2$, so its left endpoint varies continuously.
Lifting the reference endpoint locally specifies the continuous lift of each other such endpoint within distance $t/2$.
For any set entering the family, $h_J$ tends to zero.
Its penalty $4(H-h_J)$ exceeds $t$ in a neighborhood of the point, excluding it from the maximum in \Cref{eq:angle}.
There are finitely many sets, so $\phi$ is continuous as a circle-valued function.

\emph{Zero mass.}
If $p_j=0$, deleting $j$ from any positive-score set containing it preserves the mass and gives a subarc.
In the common lift, the new left endpoint is at least as large and the score cannot decrease.
Thus $H$ and $\phi$ are independent of $\theta_j$.
Here and below $m$ stays fixed at $n+1$.

\emph{Choosing signs.}
As $\alpha$ varies, a piece changes sign at the two events $\theta_j\pm t/4$.
Choose $\alpha$ at the midpoint of a longest gap among all $2m$ events.
The gap has length at least $t/(2m)$, and the events are invariant under a half turn.
Thus every piece lies at distance at least $t/(4m)$ from both boundaries of the chosen semicircle.
Each nonempty sign class fits in an arc of length at most $t/2-t/(2m)$.
If a sign class has mass $p>2/3$ for agent $i$, its angular margin is at least $t/(2m)$.
By \Cref{eq:score}, $H_i\ge\min\{p-2/3,t\}$.
Thus $H_i<t$ implies $p<2/3+t$, giving the claimed discrepancy bound.
\end{proof}

To compute the response it suffices to examine $m^2$ ordered pairs of angles.
Adding every piece on $I_J$ to $J$ preserves both endpoints and can only increase its score, so both maxima are attained among these enlarged sets.
For each ordered pair, including identical endpoints, take the counterclockwise arc if its length is less than $t/2$ and its mass exceeds $2/3$.

With a reference left endpoint in $[0,t)$, all lifted left endpoints and $\widetilde\phi$ lie in $(-t/2,3t/2)$.
A shift of at most one turn therefore suffices for each lift.
Once we locate the cuts among the density breakpoints, the scores and lifted responses on each branch are affine in the lengths, angles and $t$, with rational coefficients independent of $t$.

\subsection{The Fixed-Point Map}\label{sec:map}

To make every $H_i<t$ as in \Cref{lem:response}, we let agents with high scores request more cake.
Such a request rules out a fixed point as long as some cake remains in reserve.
The angle equations will ensure that the reserve survives (\Cref{sec:gap}).

Agent $i$ requests a length $b_i$ for piece $i$ and chooses a point $w_i$ in a square to specify its angle.
The domain is the polytope
\[
    b_i\ge0,\qquad \sum_{i=1}^n b_i\le1,\qquad w_i\in[-t,t]^2\quad(i\in[n]).
\]
Piece zero, the \emph{reference piece}, holds the reserve at angle zero.

\paragraph{Decoding.}
We use the boundary of the square as our circle.
To extend the encoding to the interior while keeping the domain convex, we let a piece shrink to zero before its angle becomes undefined.

Let $u_t:\R/t\Z\to\partial[-t,t]^2$ parametrize the boundary counterclockwise at speed eight starting at $(t,t)$.
Write $[w]_c$ for coordinatewise clipping to $[-c,c]$ and put $\Pi_t(w)=w+[w]_{t-\imn{w}}$.
For $s=\imn{w}$,
\[
    \imn{\Pi_t(w)}=s+\min\{s,t-s\}=\min\{2s,t\}.
\]
Thus $\Pi_t$ sends the outer annulus $t/2\le s\le t$ to the boundary and fixes the boundary pointwise.

With $\pos{x}=\max\{x,0\}$, set
\[
    r_i=\min\{b_i,\pos{2\imn{w_i}/t-1}\},\qquad
    r_0=1-\sum_{i=1}^n r_i.
\]
For $i\in[n]$ with $r_i>0$, define $\theta_i$ by $u_t(\theta_i)=\Pi_t(w_i)$.
Use angle zero for every piece of length zero.
Compute $H_i$ for each agent and $\phi_i$ whenever $H_i>t/4$.

\paragraph{Updating.}
Agent $i$ requests more length when $H_i$ exceeds $t/2+t^{i+1}$, subject to the cap imposed by earlier requests.
For $H_i\ge t/2$ we turn the piece toward the response angle, offset by $t^{n+i+1}$.
Below $t/2$ we clip the update to a square that shrinks to the origin as $H_i$ decreases to $t/4$.
The distinct powers of $t$ will let us rule out a vanishing reference piece (\Cref{sec:gap}).

In order $i=1,\ldots,n$, compute
\[
 \begin{aligned}
 B_i&=\min\left\{\pos{b_i+H_i-t/2-t^{i+1}},\,1-\sum_{j<i}B_j\right\},\\
 W_i&=\begin{cases}
     0,& H_i\le t/4,\\
     \bigl[u_t(\phi_i+t^{n+i+1})\bigr]_{\min\{t,\,4H_i-t\}},& H_i>t/4.
 \end{cases}
 \end{aligned}
\]
The cap keeps the partial sums in $[0,1]$, and $W_i$ lies in the square.

\paragraph{Continuity and evaluation.}
Consider a convergent sequence of inputs.
The lengths converge, and the angles of pieces with positive limiting length converge on the circle.
By compactness every subsequence has a further subsequence along which all angles converge.
Pieces of limiting length zero have zero mass for every agent.
By \Cref{lem:response}, their limiting angles have no effect on any limiting score or any response where defined.
At $H_i=t/4$, the bound $\imn{W_i}\le\pos{4H_i-t}$ gives continuity.
Continuity of $B_i$ follows by induction.

For fixed rational $t$, division by $t$ is a rational scaling and both $u_t$ and its inverse have four affine branches for angles in $[0,t)$.
Thus polynomially many adaptive linear comparisons suffice to enumerate the arcs and select affine update formulas.
Break ties consistently and propagate coefficients along the selected branch.
If $t$ has polynomial bit length, the rational constants have a common denominator $D$ and a magnitude bound $V\ge1$ of polynomial bit length.
At depth $d$ of binary additions and rational scalings, each coefficient lies in $D^{-(d+1)}\Z$ and has magnitude at most $(2V)^{d+1}$.
This gives the polynomial description required by the fixed-point theorem~\cite{EY}.

To see when a request can be blocked, call the indices in $S=\{i\in[n]:b_i>0\}$ \emph{active} at a fixed point.

\begin{lemma}[Active Equations]\label{lem:active}
At a fixed point $r_i=b_i$ for every $i\in[n]$ and $S$ is nonempty.
For $i\in S$ we have \begin{equation}\label{eq:system} H_i-t/2=t^{i+1}, \qquad \theta_i-\phi_i=t^{n+i+1}\pmod t, \end{equation} with the possible exception of the score equation for $i=\max S$ when $r_0=0$.
If $r_0>0$, then $H_i\le t/2+t^{i+1}<t$ for every $i\in[n]$.
\end{lemma}
\begin{proof}
A positive request $b_i=B_i$ forces $H_i\ge t/2+t^{i+1}$.
Thus $4H_i-t\ge t$ and the clipping of $W_i$ is inactive.
It follows that $\imn{w_i}=t$, $r_i=b_i$ and \[ u_t(\theta_i)=\Pi_t(w_i)=w_i=u_t(\phi_i+t^{n+i+1}). \]
This proves the angle equation.
We have $r_i=b_i$ also when $b_i=0$.
If $S$ were empty, all mass would lie on piece zero, giving $H_1=\min\{1/3,mt\}>t$ and hence $B_1>0$, a contradiction.

The slack in the cap on $B_i$ is now \[ 1-\sum_{j\le i} b_j=r_0+\sum_{j>i} r_j. \]
For $i\in S$ this is positive unless $r_0=0$ and $i=\max S$.
Whenever the cap is slack, the update forces equality in the score equation for a positive request and $H_i\le t/2+t^{i+1}$ for a zero request.
If $r_0>0$ every cap is slack, and $t/2+t^{i+1}\le t/2+t^2<t$.
\end{proof}

Even an exact fixed point can give lengths for which \emph{every} signing misses the bound.
Take one agent of density $1$ and set
\[
 h=t/2+t^2,\qquad b_1=2/3+h-t^3/4,\qquad
 \theta_1=t/2-h/4,\qquad w_1=u_t(\theta_1).
\]
Here $2/3<b_1<1$ and $t^3<\theta_1<t/2$.
The joint arc scores $4(t/2-\theta_1)=h$, and the singleton $\{1\}$ scores $b_1-2/3=h-t^3/4$.
Hence $H_1=h$ and $\phi_1=\max\{0,\theta_1-t^3\}=\theta_1-t^3$.
Both updates fix the given point.
Yet even opposite signs give discrepancy $2b_1-1>1/3$.
The constant term of $b_1$ is exactly $2/3$.
We next show how to recover a valid division this way in general.

\subsection{The Perturbation}\label{sec:gap}

Both remaining tasks turn on the rank of \Cref{eq:system} on a fixed affine branch.
If $r_0=0$, fixing one angle by rotation leaves more equations than variables.
If $r_0>0$, the system is square and full rank lets us recover the lengths.
Write $z$ for the circumference. A row dependence would give a polynomial vanishing at $z=t$, yet nonzero because of the distinct powers of $z$.
We choose $t$ so small that the lowest nonzero term determines the sign.
The same estimate certifies the lengths at $z=0$.

\begin{lemma}[Rank and Recovery]\label{lem:upper-rank}
For an integer $A\ge2$, set $M=(2n+3)!\,(3A)^{2n+3}$ and $t=1/(4M+1)$.
Let $C$ be an integer matrix with at most $2n$ rows and columns, and let \[ y_\ell(z)=c_\ell+d_\ell z+Lz^{j_\ell}, \qquad j_\ell\in\{2,\ldots,2n+1\}\ \text{pairwise distinct}. \]
All entries of $C$ and all coefficients of $y$ are integers of absolute value at most $A$, with $L>0$.
If $CX=y(t)$ is consistent, then $C$ has full row rank.
If the system is consistent and $C$ is square, put $X(z)=C^{-1}y(z)$.
Every inequality $uX+v+wz\ge0$ with integer coefficients of absolute value at most $A$ that holds at $(X(t),t)$ also holds at $(X(0),0)$.
\end{lemma}
\begin{proof}
The determinants below have order at most $2n+1$ and only their last column depends on $z$.
The permutation expansion bounds every coefficient by $M$ in absolute value.
For any nonzero such determinant $P$, let $p_q$ be its lowest-degree nonzero coefficient.
Then \[ \bigl|t^{-q}P(t)-p_q\bigr|\le \frac{Mt}{1-t}=\frac14<|p_q|. \]
In particular $P(t)$ has the sign of $p_q$.

Suppose $p$ rows of $C$ are minimally dependent.
On these rows take $p-1$ independent columns and append the restriction of $y(z)$.
Consistency forces the determinant to vanish at $t$.
Yet the coefficient of each $z^{j_\ell}$ is $L$ times the corresponding cofactor, since the exponents are distinct and exceed one.
Some cofactor is nonzero, including when $p=1$.
This contradicts the sign estimate.

For the second assertion, apply the same estimate to \[ \det\begin{pmatrix}C&y(z)\\-u&v+wz\end{pmatrix} =(\det C)\bigl(uX(z)+v+wz\bigr). \]
If the factor in parentheses were negative at zero, it would remain negative at $t$.
\end{proof}

\paragraph{Choosing the scale.}
To bound $A$ independently of $t$, we work directly with \Cref{eq:system} in lengths and angles.
This keeps the factor $1/t$ in the square decoder out of the system.
Omit empty pieces without changing $m$, and eliminate one positive length using the unit sum.
Write $X$ for the free lengths and angles.
Fix the affine branches of the scores and lifted responses at the configuration under consideration.
In the penalty term of \Cref{eq:angle}, expand $H_i$ on its chosen branch even when its fixed-point value is known.
This keeps each lifted response affine in $(X,z)$ and confines $z^{i+1}$ to the score equation.
Since $\theta_i\in[0,t)$ and $\widetilde\phi_i\in(-t/2,3t/2)$, lifting a congruence adds at most two turns.
Thus each row has the form $a_\ell X=\beta_\ell+\gamma_\ell z+z^{j_\ell}$, with the distinct powers from \Cref{eq:system}.

Let $\mathcal D$ be the set of breakpoints, slopes and intercepts of the $F_i$, and let $\den(a)$ be the positive denominator of $a$ in lowest terms.
Set \[ L=6\prod_{a\in\mathcal D}\den(a), \qquad U=\max\bigl(\{L\}\cup\{|La|:a\in\mathcal D\}\bigr), \qquad A=64mU. \]
These numbers have polynomial bit length and can be computed from prefix sums of block masses.
Multiplying each row by $L$ gives $CX=y(z)$ as in \Cref{lem:upper-rank}.

After elimination each endpoint $x_j$ has coefficients in $\{0,\pm1\}$, including its constant term.
Thus $LF_i(x_j)$ and $Lp_j$ have coefficients bounded by $2U$ and $4U$, respectively.
An arc length is a difference of angles plus at most one turn.
By \Cref{eq:score,eq:angle}, the resulting bounds are $5mU$ for $Lh_J,LH$ and $(1+40m)U$ for $L\widetilde\phi$.
The angle and turn terms keep the bound below $A$.

\begin{proof}[Proof of the Upper Bound in \Cref{thm:main}]
Choose $t$ by \Cref{lem:upper-rank} with this $A$.
Since $\log M=O(n\log(nA))$, the powers of $t$ used in the map have polynomial bit length.
Find an exact rational fixed point in \PPAD\ by \Cref{sec:map} and~\cite{EY}.
Let $S$ be its active set and $k=|S|$.

\emph{Keeping the reference piece.}
Suppose $r_0=0$.
Piece zero then has zero mass for every agent, so its prescribed angle has no effect on the responses.
Rotate all surviving angles to set $\theta_h=0$ for $h=\max S$.
By \Cref{lem:response}, this preserves every score and every angle difference in \Cref{eq:system} modulo $t$.
All $k$ angle equations and the $k-1$ score equations for $i\ne h$ still hold.
Select an affine branch at the rotated configuration and eliminate $r_h$ using the unit sum.
The resulting $2k-1$ equations in $2k-2$ variables are consistent, contradicting \Cref{lem:upper-rank}.

\emph{Fixing the signs.}
Since $r_0>0$, \Cref{lem:active} gives $H_i<t$ for all $i$.
Use \Cref{lem:response} to choose signs $\sigma_j$ with discrepancy at most $1/3+2t$, assigning signs arbitrarily on empty pieces.

\emph{Recovering the lengths.}
Eliminate $r_0$ and keep $\theta_0=0$.
By \Cref{lem:active,lem:upper-rank}, the $2k$ active equations in $2k$ variables have a nonsingular matrix $C$.
We use the constant terms of the lengths in $X(z)=C^{-1}y(z)$.
With the signs fixed, we need only preserve the density cells of the endpoints and the inequalities certifying a valid division.

For each endpoint $x_j$ choose a closed cell $Q_j$ containing it in the common refinement of the density partitions.
At $(X(t),t)$ all lengths are nonnegative, each $x_j\in Q_j$ and every agent satisfies \[ -\frac13-2z \ \le\ \sum_{j=0}^n \sigma_j\bigl(F_i(x_{j+1})-F_i(x_j)\bigr) \ \le\ \frac13+2z . \]
On the chosen cells these are weak affine inequalities in $(X,z)$.
After multiplication by $L$, the integer coefficients for lengths and cell membership have absolute value at most $2U$.
Each scaled piece mass contributes at most $4U$ per coefficient, so the discrepancy inequalities have coefficients bounded by $(4m+2)U<A$.

By \Cref{lem:upper-rank} these inequalities hold at $(X(0),0)$.
The closed cells certify the masses even at breakpoints. No other branch choices need to persist as $z$ decreases.
The determinant bounds let us solve $CX(0)=y(0)$ in polynomial time.
Discard empty pieces and merge neighbors of the same sign.
This gives at most $n$ cuts and discrepancy at most $1/3$.
\end{proof}

\section{Open Questions}\label{sec:conclusion}

Our hardness proof for $\CH_{<1/3}$ uses five blocks per agent.
Four suffice at every fixed rational tolerance $\eps<1/3$, but the wire of width $1-3\eps$ in \Cref{cor:blocks} vanishes at the threshold.
Does $\CH_{<1/3}$ remain \PPA-hard with three or four blocks per agent?

At equality, can we find in polynomial time a division with at most $n$ cuts that makes both shares worth at least a third to everyone?
Such an algorithm would resolve the constant-error question of~\cite{DFHM}.
Alternatively, does the \PPAD-hardness known for small constant error~\cite{FFGZ} extend to $1/3$?

\section*{AI Disclosure}

We used OpenAI's Codex to explore counterexamples, develop constructions, verify proof arguments and references, and assist with drafting and editing the manuscript.
It contributed to the proof ideas in \Cref{sec:overview}, the gate construction and its behavior at equality in \Cref{sec:hard}, and the continuity and perturbation arguments in \Cref{sec:upper}. We will post a more readable verion soon.
\printbibliography
\end{document}